\documentclass[12pt]{article}

\usepackage{amsmath}
\usepackage{amssymb}
\usepackage{amsthm}

\newtheorem{proposition}{Proposition}[section]
\newtheorem{theorem}[proposition]{Theorem}

\newtheorem{definition}[proposition]{Definition}
\newtheorem{corollary}[proposition]{Corollary}
\newtheorem{example}[proposition]{Example}

\title{$p$-Adic Nonlinear Schr\"odinger Equation and Exact Gausson Solutions}

\author{Oktay K Pashaev \\
Department of Mathematics \\ Izmir Institute of Technology \\ Izmir 35430, Turkey}

\begin{document}

\maketitle              

\begin{abstract}
We establish a direct bridge between $p$-adic string theory and $q$-deformed quantum mechanics by reformulating the static $p$-adic string tachyon equation as a $q$-deformed dispersive nonlinear equation with the deformation parameter identified with a prime number $q = p$, and interpreting its kinetic operator as the vanishing-frequency limit of a $q$-deformed oscillator. Using the evolution operator of the linear heat equation, we derive parameter-dependent Gaussian squeezing identities that yield exact localized Gausson solutions for the non-local $p$-dispersive operator. Extending this framework to non-relativistic dynamics, we introduce two complementary $U(1)$-invariant nonlinear models governed by the same $p$-deformed dispersion. First, we formulate the $p$-adic $p$-logarithmic nonlinear Schr\"odinger equation incorporating a Tsallis/Box--Cox $p$-logarithmic nonlinearity $\mathrm{Ln}_p |\Psi|$. In the linear regime, we construct the exact $p$-deformed Galilean boost generator, derive deformed Kamp\'e de F\'eriet polynomial solutions, and expand the energy dispersion and group velocity in terms of Bernoulli polynomials. In the nonlinear regime, we obtain exact plane wave and rest-frame $p$-adic Gausson solutions, demonstrating that the non-local $p$-adic dispersion naturally pairs with non-extensive $p$-logarithmic self-interaction and smoothly recovers the Bialynicki-Birula--Mycielski logarithmic Schr\"odinger equation in the continuous limit $p \to 1$. Second, expressing the two-component conjugate field doublet in the computational qubit basis $\{|0\rangle, |1\rangle\}$, we construct the integrable $p$-adic dispersive nonlinear Schr\"odinger equation within the Ablowitz--Kaup--Newell--Segur (AKNS) hierarchy, deriving its explicit Zakharov--Shabat Lax pair and Bernoulli expansion of higher-order integrable flows.
\end{abstract}


\section{Introduction}

In the traditional formulation of wave mechanics and field theory, the dispersion relation of a free excitation is often treated as a rigid, fixed axiom---either parabolic in the non-relativistic regime or hyperbolic in the relativistic one. However, experience drawn from condensed matter physics, low-dimensional structures such as Dirac films, and effective media suggests a fundamentally different perspective: a dispersion law is not an immutable attribute of an isolated particle, but a characteristic of the underlying medium and geometry. By engineering or deforming the medium, one reshapes the dispersion relation itself, and this modified dispersion naturally selects a compatible nonlinearity capable of balancing dispersion to support coherent localized states. Following this paradigm, we have previously developed a framework based on $q$-deformed dispersion relations and the associated nonlinear integrable hierarchy \cite{PashaevRelativ, P2, P3}. In this approach, the $U(1)$ phase invariance of the nonlinear Schr\"odinger (NLS) dynamics---requiring the coupled pair of complex-conjugate fields $(\psi, \bar\psi)$---naturally embeds the system into a two-component Dirac-type spectral operator, generating an entire hierarchy of deformed nonlinear flows.

In the present work, we extend this constructive viewpoint from the Archimedean continuous media to the ultrametric, non-Archimedean setting by introducing two complementary nonlinear realizations of the $p$-deformed dispersion relation, where the deformation parameter $q = p$ is identified with a prime number. First, we construct the $p$-adic $p$-logarithmic nonlinear Schr\"odinger equation, in which the standard spatial differential operator is replaced by the $p$-dispersive bracket $\left[-\frac{1}{2}\Delta\right]_p$ while the self-interaction is governed by the $p$-deformed logarithm $\mathrm{Ln}_p |\psi|$ \cite{boxcox,tsallis}, preserving the fundamental $U(1)$ symmetry of the dynamics. Serving as an analytically tractable realization of our $q$-deformed dispersion program, this model admits exact localized solutions in the form of rest-frame $p$-adic Gaussons \cite{bb, BBM} and smoothly recovers the classical Bialynicki-Birula--Mycielski logarithmic NLS structure in the continuous limit $p \to 1$. Second, to restore complete integrability, we rewrite the two-component field doublet in the computational qubit basis $\{|0\rangle, |1\rangle\}$ and formulate the integrable $p$-adic dispersive nonlinear Schr\"odinger equation via the AKNS recursion operator, establishing its explicit Zakharov--Shabat Lax pair representation and infinite Bernoulli hierarchy of higher-order integrable flows.

\section{$p$-Adic String Equation}
  In $p$-adic string theory in one (time) dimension, the following equation, admitting an exact solution, was derived:
\begin{equation}
p^{-\frac{1}{2}\frac{d^2}{d t^2}}\phi = \phi^p,\label{padicstring}
\end{equation}
where $p$ is a prime number. The more general d'Alembertian operator $\square = -\partial^2_t + \nabla^2$ is involved in the equation of infinite order:
\[
p^{-\frac{1}{2}\square}\phi = \phi^p.
\]
A discussion of the initial value problem for this type of equations, along with an extensive list of references, can be found in \cite{BarnabyKamran}. We note that for static field configurations, this equation reduces to:
\[
p^{-\frac{1}{2}\Delta}\phi = \phi^p,
\]
which can be rewritten identically as:
\[
\frac{p^{-\frac{1}{2}\Delta}-1}{p-1}\phi = \frac{\phi^p-\phi}{p-1}.
\]
The latter form allows us to express this relation as
\[
\left[-\frac{1}{2}\Delta\right]_p\phi = \frac{\phi^p-\phi}{p-1},
\]
 which we call the $p$-dispersive ($p$-diffusive) equation of the $p$-adic string, where the $q$-deformation parameter is identified with the prime number $p$.

 If we take the "classical" limit $p \rightarrow 1$, this equation reduces to the stationary logarithmic Schr\"odinger equation:
\begin{equation}
\Delta \phi + 2 \phi \ln \phi = 0.\label{logSchrodinger}
\end{equation}
It was also derived in \cite{gerasimov}, where the authors explored the effective Lagrangian of the $p$-adic string and took the formal limit $p \rightarrow 1$ to map the highly complex, non-local $p$-adic string theory to a simpler, local field theory. This limit was subsequently used to study tachyon condensation by \cite{ghoshal}. Here, we propose to view the $p$-adic string equation as a $q$-deformed dispersive equation, where we identify the prime $p$ as the deformation parameter $q$. This perspective unifies two paradigms in mathematical physics: non-Archimedean ($p$-adic) quantum mechanics and quantum calculus.   
In \cite{galindo}, a non-Archimedean realization of the Fock representation of $q$-oscillator algebras was proposed, implying that many quantum models constructed using $q$-oscillator algebras are inherently non-Archimedean models---in particular, $p$-adic quantum models. While \cite{galindo} realizes $q$-oscillator algebras directly on functions over the $p$-adic field $\mathbb{Q}_p$ using Vladimirov-type operators, here we remain on the real continuum $\mathbb{R}$ and encode the $p$-adic string structure through the $q$-deformed exponential dispersion operator $\left[-\frac{1}{2}\Delta\right]_p$ at $q = p$.

\subsection{$q$-Oscillator Origin of $q$-Deformed Dispersion}

The $p$-dispersive kinetic operator $\left[-\frac{1}{2}\Delta\right]_p$ admits a direct physical interpretation via the first quantization of a $q$-deformed harmonic oscillator in the vanishing-frequency (free-particle) limit $\omega \to 0$. Consider the non-symmetric (Arik--Coon) $q$-oscillator Hamiltonian
\[
H_{q} = \hbar\omega \, [N]_{{q}} = \hbar\omega \, \frac{{q}^N - 1}{{q} - 1}, \qquad N = \frac{H_0}{\hbar\omega} - \frac{1}{2},
\]
where $H_0 = \frac{P^2}{2m} + \frac{1}{2}m\omega^2 x^2$ (denoting particle momentum by $P$ to distinguish it from the prime $p$). In the free-particle limit $\omega \to 0$ at finite kinetic energy, the occupation number $N \sim \frac{P^2}{2m\hbar\omega}$ diverges; hence, preserving a non-trivial deformation requires scaling 
the oscillator parameter $q$ with $\omega$ (in units where the characteristic energy scale is normalized to unity) according to
\[
q(\omega) = p^{\hbar\omega} = \exp(\hbar\omega \ln p),
\]
where $p$ is the fixed prime base.
Taking the zero-coupling limit $\omega \to 0$ yields the deformed free-particle dispersion
\[
\lim_{\omega \to 0} H_{{q}} = \lim_{\omega \to 0} \frac{\hbar\omega \, \big(p^{\frac{P^2}{2m} + \frac{1}{2}m\omega^2 x^2 - \frac{\hbar\omega}{2}} - 1\big)}{p^{\hbar\omega} - 1} = \frac{p^{\frac{P^2}{2m}} - 1}{\ln p}= \frac{p-1}{\ln p}\left[ \frac{P^2}{2 m}\right]_p.
\]
Upon first quantization ($P \to -i\hbar\nabla$), rescaling by $\frac{\ln p}{p-1}$, and setting $\hbar = m = 1$, this reproduces precisely the $p$-dispersive kinetic operator $\left[-\frac{1}{2}\Delta\right]_p$.

\section{Evolution Operator for Heat Equation and Gaussian Squeezing}
\begin{proposition}
The action of the heat evolution operator on a generic Gaussian function is given by:
\[
\exp \left({\beta \frac{d^2}{d x^2}}\right) \exp \left({-\alpha x^2}\right) = \frac{1}{\sqrt{1 + 4 \alpha \beta}}\exp \left({-\frac{\alpha}{1 + 4\alpha \beta} x^2}\right).
\]
\end{proposition}
\begin{proof}
For the linear heat equation,
\[
\phi_t = \nu \phi_{xx},
\]
defined on $-\infty < x < \infty$ with the initial profile $\phi(x,0)=\phi_0(x)$, the unique solution is represented by:
\[
\phi(x,t) = \frac{1}{\sqrt{4\pi \nu t}} \int^\infty_{-\infty} e^{- \frac{(x-y)^2}{4 \nu t}}\phi_0(y) dy.
\]
This implies the evolution operator form:
\[
\phi(x,t) = e^{\nu t \frac{d^2}{d x^2}}\phi_0(x).
\]
For the localized initial profile $\phi_0(x) = \delta(x)$, it yields the fundamental solution of the heat equation for $t>0$:
\[
\phi(x,t) = \frac{1}{\sqrt{4\pi \nu t}} e^{- \frac{x^2}{4 \nu t}}.
\]
At a reference time $t = t_0$, we then have:
\[
\phi(x,t_0) = \frac{1}{\sqrt{4\pi \nu t_0}} e^{- \frac{x^2}{4 \nu t_0}}.
\]
However, these two Gaussian configurations are dynamically connected by the evolution operator via:
\[
\phi(x,t) = e^{\nu (t-t_0) \frac{d^2}{d x^2}}\phi(x, t_0).
\]
Indeed, this form explicitly satisfies the heat equation and satisfies the initial state condition $\lim_{t \rightarrow t_0} \phi(x,t) = \phi(x,t_0)$. This shows how the evolution operator acts on the Gaussian state:
\[
e^{\nu (t-t_0) \frac{d^2}{d x^2}} e^{- \frac{x^2}{4 \nu t_0}} = \sqrt{\frac{t_0}{t}} e^{- \frac{x^2}{4 \nu t}} = \sqrt{\frac{t_0}{t}} e^{- \frac{t_0}{t} \frac{x^2}{4 \nu t_0}}.
\]
Expressing this relation in terms of the new parameters $\alpha$ and $\beta$, defined by
\[
t_0 = \frac{1}{4\nu \alpha}, \quad t = \frac{\beta}{\nu} + t_0,
\]
yields the desired result.
\end{proof}
Instead of the parameter $\beta$, let us introduce a new parameter $q$,
\[
q = \frac{1}{1+ 4\alpha \beta},
\]
so that the squeezing of the Gaussian function is governed by the following proposition.
\begin{proposition}
The parameter-dependent squeezing satisfies:
\[
\exp \left({\frac{1-q}{4 \alpha q} \frac{d^2}{d x^2}}\right) \exp \left({-\alpha x^2}\right) = \sqrt{q} \exp \left(- q \alpha x^2 \right) = \sqrt{q}\left( \exp \left(- \alpha x^2 \right)\right)^q.
\]
\end{proposition}
From this formula, replacing $\alpha$ by the new parameter
\[
\gamma = \frac{1-q}{4 \alpha\, q},
\]
we obtain the next result.
\begin{proposition}
The evolution action on the profile $\Phi(x)$ satisfies:
\[
\exp \left( {\gamma\frac{d^2}{d x^2}}\right) \Phi(x) = \sqrt{q} \,\Phi^q(x),
\]
where
\[
\Phi(x) = \exp \left(- \frac{1-q}{4 \gamma q} x^2 \right).
\]
Denoting $\gamma = a \ln q$, this yields:
\[
q^{ {a\frac{d^2}{d x^2}}} \Phi(x) = \sqrt{q} \,\Phi^q(x),
\]
where
\[
\Phi(x) = \exp \left(- \frac{1}{4a} \frac{1-q}{ q \ln q} x^2 \right).
\]
\end{proposition}
By rescaling the function $\Phi$, we can eliminate the coefficient in the nonlinear term, leading to the following theorem.
\begin{theorem}
The Gaussian function
\[
\phi(x) = q^{\frac{1}{2(q-1)}} \exp \left( - \frac{1}{4a} \frac{1-q}{ q \ln q} x^2 \right)
\]
is an exact solution of the non-local nonlinear equation:
\begin{equation}
q^{ {a\frac{d^2}{d x^2}}} \phi(x) = \phi^q(x).\label{qdispersivestring}
\end{equation}
For $q > 1$ and $a < 0$, this solution represents a bounded Gaussian exponential that vanishes at infinity.
\end{theorem}
\begin{corollary}
For $a = -1/2$, the function
\[
\phi(x) = q^{\frac{1}{2(q-1)}} \exp \left( - \frac{1}{2} \frac{1-q}{ q \ln q} x^2 \right)
\]
is an exact solution of the $p$-adic string equation (\ref{padicstring}), written as:
\[
q^{ {-\frac{1}{2}\frac{d^2}{d x^2}}} \phi(x) = \phi^q(x),
\]
where $p = q > 1$.
\end{corollary}
It is instructive to represent the above nonlinear string equations in the $q$-dispersive form. By employing the $q$-dispersion operator,
\[
\left[a \frac{d^2}{d x^2} \right]_q = \frac{q^{a \frac{d^2}{d x^2}} - 1}{q-1},
\]
we arrive at the following proposition.
\begin{proposition}
The function
\[
\phi(x) = q^{\frac{1}{2(q-1)}} \exp \left( - \frac{1}{4a} \frac{1-q}{ q \ln q} x^2 \right)
\]
is a solution of the $q$-dispersive nonlinear $p$-adic string equation:
\begin{equation}
\left[a \frac{d^2}{d x^2} \right]_q \phi(x) = \frac{\phi^q(x)-\phi(x)}{q-1}.\label{qstring}
\end{equation}
\end{proposition}
Taking the continuous limit $q \rightarrow 1$, we recover the local equation,
\[
a \frac{d^2}{d x^2} \phi = \lim_{q \rightarrow 1}\frac{\phi^q(x)-\phi(x)}{q-1} = \phi(x)\lim_{q \rightarrow 1}\frac{e^{(q-1) \ln \phi(x)}-1}{q-1} = \phi(x)\ln \phi(x),
\]
and the corresponding Gaussian solution:
\[
\lim_{q \rightarrow 1} \phi(x) = \lim_{q \rightarrow 1} q^{\frac{1}{2(q-1)}}\exp \left( - \frac{1}{4a} \frac{1-q}{ q \ln q} x^2 \right) = \sqrt{e} \exp \left( \frac{1}{4a} x^2 \right).
\]
\begin{corollary}
In the limit $q \rightarrow 1$, the function
\[
\phi(x) = \sqrt{e} \exp \left( \frac{1}{4a} x^2 \right)
\]
is an exact solution of the logarithmic nonlinear equation:
\[
a \frac{d^2}{d x^2} \phi = \phi(x)\ln \phi(x).
\]
\end{corollary}
\begin{corollary}
For $a = -1/2$, the function
\[
\phi(x) = \sqrt{e} \exp \left( -\frac{1}{2} x^2 \right)
\]
is an exact solution of the logarithmic nonlinear equation (\ref{logSchrodinger}) in one dimension:
\[
\frac{d^2}{d x^2} \phi + 2\phi(x)\ln \phi(x) = 0.
\]
\end{corollary}
\begin{corollary}
The $p$-adic string equation
\[
p^{ {-\frac{1}{2}\frac{d^2}{d x^2}}} \phi(x) = \phi^p(x)
\]
can be represented as the $p$-dispersive nonlinear equation,
\begin{equation}
\left[-\frac{1}{2}\frac{d^2}{d x^2} \right]_p \phi(x) = \frac{\phi^p(x)-\phi(x)}{p-1}, \label{pdispersivestring}
\end{equation}
with the exact soliton solution:
\[
\phi(x) = p^{\frac{1}{2(p-1)}} \exp \left( - \frac{p-1}{2 p \ln p} x^2 \right).
\]
\end{corollary}
This representation naturally introduces the nonlinear term in the form of the $p$-logarithm, which is closely related to the non-additive Tsallis entropy framework.

\section{$p$-Dispersive $p$-Logarithmic Nonlinear Schr\"odinger Equation}

The $p$-adic string equation, represented as the $p$-dispersive nonlinear equation (\ref{pdispersivestring}), suggests a natural generalization to the time-dependent nonlinear Schr\"odinger equation. Working in dimensionless energy units (with the characteristic energy scale normalized to unity, and setting $\hbar = m = 1$ in the nonlinear analysis below), we consider
\begin{equation}
i \hbar \frac{\partial \Psi}{\partial t}= \left[-\frac{\hbar^2}{2m}\frac{\partial^2}{\partial x^2} \right]_p \Psi - \kappa (|\Psi|^{p-1}-1) \Psi.\label{ppLogSchrodinger}
\end{equation}

In the limit $p \rightarrow 1$, it yields the time-dependent Schr\"odinger equation for a free particle:
\[
i \hbar \frac{\partial \Psi}{\partial t}= -\frac{\hbar^2}{2m}\frac{\partial^2}{\partial x^2}  \Psi.
\]
On the other hand, if $p \neq 1$ but $\kappa = 0$, it reduces to the $p$-dispersive linear Schr\"odinger equation:
\begin{equation}
i \hbar \frac{\partial \Psi}{\partial t}= \left[-\frac{\hbar^2}{2m}\frac{\partial^2}{\partial x^2} \right]_p \Psi.\label{pDispersiveSchrodinger}
\end{equation}
The study of equation (\ref{pDispersiveSchrodinger}) can be conducted in a manner analogous to our treatment of the $q$-diffusive heat equation
\cite{NalciPashaevViscousBurgers}. It can be expressed in the form:
\[
S \Psi \equiv \left(i \hbar \frac{\partial}{\partial t} - H\right) \Psi = 0,
\]
where the Hamiltonian operator,
\[
H =  \left[-\frac{\hbar^2}{2m}\frac{d^2}{d x^2} \right]_p,
\]
determines the evolution operator:
\[
U(t) = e^{- \frac{i}{\hbar} H t} = e^{{- \frac{i}{\hbar} t } \left[-\frac{\hbar^2}{2m}\frac{d^2}{d x^2} \right]_p}.
\]
This operator solves the initial value problem with $\Psi(x,0)= \psi(x)$ via:
\[
\Psi(x,t) = e^{{- \frac{i}{\hbar} t } \left[-\frac{\hbar^2}{2m}\frac{d^2}{d x^2} \right]_p} \psi(x).
\]
The following $p$-deformed Galilean boost operator,
\[
K = x + t \frac{\ln p}{p-1}\frac{i\hbar}{m}\frac{d}{dx}p^{-\frac{\hbar^2}{2m}\frac{d^2}{dx^2}},
\]
commutes with the Schr\"odinger operator $S$, $[K, S] = 0$, and generates the dynamical symmetry of the equation. Consequently, if $\Psi_1(x,t)$ is a solution of (\ref{pDispersiveSchrodinger}), then $\Psi_2(x,t) = K \Psi_1(x,t)$ is also a solution. It satisfies the Heisenberg evolution:
\[
i \hbar \frac{\partial K}{\partial t} = [H,K],
\]
and can be integrated to give:
\[
K(t) = e^{- \frac{i}{\hbar} H t} K(0) e^{ \frac{i}{\hbar} H t} = e^{- \frac{i}{\hbar} H t} x \,e^{ \frac{i}{\hbar} H t}.
\]
\subsubsection{Plane Wave Solutions}
Equation (\ref{ppLogSchrodinger}) admits two trivial constant solutions, $\Psi = 0$ and $\Psi = 1$. In addition, it possesses non-trivial plane wave solutions. Indeed, if we substitute $\Psi(x,t) = e^{i \theta(x,t)}$, where $\theta(x,t)$ is a real-valued function of two variables, the nonlinear term vanishes identically, and the equation (\ref{ppLogSchrodinger}) reduces to the linear system (\ref{pDispersiveSchrodinger}).
\begin{proposition}
The plane wave solution of (\ref{ppLogSchrodinger}) serves as the generating function:
\[
\Psi(x,t) = \exp\left[ \frac{i}{\hbar}\left(P x - \left[\frac{P^2}{2m} \right]_p t \right)\right] = \sum^\infty_{n=0} H^{(p)}_n(x,t)\left(\frac{i}{\hbar} \right)^n \frac{P^n}{n!}
\]
for the deformed Kamp\'{e} de F\'{e}riet complex polynomials:
\[
H^{(p)}_n(x,t) = \exp \left(-\frac{i}{\hbar}t \left[-\frac{\hbar^2}{2m}\frac{d^2}{d x^2} \right]_p\right) x^n.
\]
\end{proposition}
\begin{corollary}
The operator $K$ generates an infinite hierarchy of polynomial solutions via the recursion relation:
\begin{eqnarray}
K H^{(p)}_n(x,t) &=& K \exp \left(-\frac{i}{\hbar}t \left[-\frac{\hbar^2}{2m}\frac{d^2}{d x^2} \right]_p\right) x^n \nonumber \\
&=& \exp \left(-\frac{i}{\hbar}t \left[-\frac{\hbar^2}{2m}\frac{d^2}{d x^2} \right]_p\right) x^{n+1} = H^{(p)}_{n+1}(x,t).
\end{eqnarray}
\end{corollary}
\begin{proposition}
The nonlinear plane wave solution of equation (\ref{ppLogSchrodinger}) is given by:
\[
\Psi(x,t) = \Psi_0 \exp\left[ \frac{i}{\hbar}\kappa (|\Psi_0|^{p-1}-1 ) t \right] \exp\left[ \frac{i}{\hbar}\left(P x - \left[\frac{P^2}{2m} \right]_p t \right)\right].
\]
\end{proposition}
In this solution, the frequency of oscillation explicitly depends on the amplitude $\Psi_0$. When $|\Psi_0| = 1$, this solution reduces back to the linear regime.

By expanding in a formal power series in powers of $\ln p$, we obtain higher-derivative corrections in terms of the Bernoulli polynomials to the standard Schr\"odinger equation:
\[
 i\hbar \frac{\partial \Psi}{\partial t} + \frac{\hbar^2}{2m}\frac{\partial^2}{\partial x^2} \Psi = \sum^\infty_{k=1}\frac{(\ln p)^k}{(k+1)!}\left( B_{k+1}\left(-\frac{\hbar^2}{2m}\frac{\partial^2}{\partial x^2} \right) - B_{k+1} \right) \Psi,
\]
and to the Galilean boost operator:
\[
K = \left( x + \frac{t}{m}i\hbar\frac{d}{dx}\right) + \frac{t}{m}i\hbar \frac{d}{dx}\sum^\infty_{k=1}\frac{(\ln p)^k}{k!} B_{k}\left(-\frac{\hbar^2}{2m}\frac{d^2}{d x^2} \right).
\]

The dispersion relation for the energy is given by:
\[
E_p = E_p(P) = \left[\frac{P^2}{2m} \right]_p = \frac{P^2}{2 m} + \sum^\infty_{k=1}\frac{(\ln p)^k}{(k+1)!}\left( B_{k+1}\left(\frac{P^2}{2m} \right) - B_{k+1} \right).
\]
By employing the wave number $k$ and frequency $\omega_p$ defined via $P = \hbar k$ and $E_p = \hbar \omega_p$, we find:
\[
\omega_p (k) = \frac{1}{\hbar}\left[\frac{\hbar^2 k^2}{2m} \right]_p.
\]
The group velocity of the wave packet is then given by:
\[
v_g = \frac{\hbar k}{m}\sum^\infty_{n=0} B_{n}\left(\frac{\hbar^2 k^2}{2m} \right)\frac{(\ln p)^n}{n!} = \frac{\hbar k}{m} \frac{\ln p}{p-1}p^{\frac{\hbar^2 k^2}{2m}}.
\]
\begin{proposition}
An exact solution of the time-dependent $p$-dispersive nonlinear Schr\"odinger equation (\ref{ppLogSchrodinger}) with $\hbar = 1$ and $m = 1$,
\begin{equation}
i \frac{\partial \Psi}{\partial t} = \left[-\frac{1}{2}\frac{\partial^2}{\partial x^2} \right]_p \Psi - \kappa (|\Psi|^{p-1}-1) \Psi,\label{1}
\end{equation}
is given by the Gausson solution:
\[
\Psi(x,t) = e^{i \left(\frac{1}{p-1} - \kappa\right)t} \left( \frac{p}{\kappa^2 (p-1)^2}\right)^{\frac{1}{2(p-1)}} \exp \left( - \frac{p-1}{2 p \ln p} x^2 \right).
\]
\end{proposition}
\begin{proof}
By seeking a stationary wave function of the form $\Psi(x,t) = e^{-iEt}\phi(x)$, we obtain the stationary equation:
\[
\left[-\frac{1}{2}\frac{d^2}{d x^2} \right]_p \phi = \kappa \phi^p + (E-\kappa)\phi.
\]
Comparing this directly with the stationary $p$-adic string equation (\ref{pdispersivestring}) easily yields the result.
\end{proof}

Unlike both the standard cubic nonlinear Schr\"odinger equation and the logarithmic nonlinear Schr\"odinger equation (recovered in the limit $p \to 1$), where Galilean invariance allows any stationary soliton to be trivially boosted into a moving wave packet via a phase-modulated translation, the $p$-dispersive nonlinear equation (\ref{1}) does not admit standard Galilean boost covariance for localized states when $p > 1$. 

\subsubsection{$p$-Logarithmic Nonlinearity}
The Gausson solution of equation (\ref{ppLogSchrodinger}) suggests introducing a new coupling constant,
\[
a = \kappa (p-1),
\]
such that (\ref{ppLogSchrodinger}) can be recast as:
\begin{equation}
i \frac{\partial \Psi}{\partial t} = \left[-\frac{1}{2}\frac{\partial^2}{\partial x^2} \right]_p \Psi - a \frac{|\Psi|^{p-1}-1}{p-1} \Psi.\label{ppLogSchrodinger1}
\end{equation}
\begin{definition}
The generalized logarithmic function, or the $p$-logarithmic function, is defined for $p \neq 1$ as:
\[
\mathrm{Ln}_p x = \frac{x^{p-1}-1}{p-1}.
\]
In the continuous limit, it reduces to the natural logarithm:
\[
\lim_{p \rightarrow 1} \mathrm{Ln}_p x = \ln x.
\]
\end{definition}
This definition was introduced in \cite{boxcox} using the parameter $\lambda = p-1$ and in \cite{tsallis} with $q = 2-p$. We note that this function structurally differs from the $q$-logarithm function derived in \cite{PY}. A remarkable fact is that the nonlinear term in (\ref{ppLogSchrodinger1}) is precisely of this deformed logarithmic type, allowing the equation to be written compactly as follows.
\begin{definition}
The $p$-dispersive nonlinear Schr\"odinger equation with $p$-deformed logarithmic nonlinearity is given by:
\begin{equation}
i \frac{\partial \Psi}{\partial t} = \left[-\frac{1}{2}\frac{\partial^2}{\partial x^2} \right]_p \Psi - a \Psi \mathrm{Ln}_p |\Psi|.\label{ppLogSchrodinger2}
\end{equation}
As is easy to verify, in the limit $p \rightarrow 1$, the nonlinear term takes the form of the Tsallis-type entropy and reduces to the standard Gibbs-Boltzmann entropy configuration:
\[
\Psi \mathrm{Ln}_p |\Psi| \rightarrow \Psi \ln |\Psi|,
\]
such that the equation collapses to the standard non-linear Logarithmic Schr\"odinger equation (LogNLS):
\begin{equation}
i \frac{\partial \Psi}{\partial t} = -\frac{1}{2}\frac{\partial^2}{\partial x^2}  \Psi - a \Psi \ln |\Psi|,\label{LogSchrodinger2}
\end{equation}
originally derived by \cite{BBM}.
\end{definition}
\begin{example}
It can be readily shown that:
\[
x \mathrm{Ln}_p x = \frac{x^p-x}{p-1} = \left[\ln x \frac{d}{d \ln x} \right]_p x.
\]
Indeed, evaluating the operator expression yields:
\[
\left[\ln x \frac{d}{d \ln x} \right]_p x = \frac{p^{\ln x \frac{d}{d \ln x}}-1}{p-1} e^{\ln x} = \frac{e^{p \ln x}-e^{\ln x}}{p-1} = \frac{x^p-x}{p-1}.
\]
This relation directly implies the functional operator form for the Tsallis-type entropy structure.
\end{example}

\begin{proposition}
In the static limit for the time-independent wave function $\Psi(x,t) = \phi(x)$ and setting $a=1$, equation (\ref{ppLogSchrodinger2}) becomes the $p$-dispersive $p$-adic string equation:
\begin{equation}
\left[-\frac{1}{2}\frac{d^2}{d x^2} \right]_p \phi(x) = \phi(x) \mathrm{Ln}_p \phi(x), \label{pdispersivestring1}
\end{equation}
with the exact static soliton solution:
\[
\phi(x) = p^{\frac{1}{2(p-1)}} \exp \left( - \frac{p-1}{2 p \ln p} x^2 \right).
\]
\end{proposition}

\begin{corollary}
In the limit $p \rightarrow 1$, we obtain the equation
\[
-\frac{1}{2}\frac{d^2}{d x^2} \phi(x) = \phi(x) \ln \phi(x),
\]
and the corresponding solution:
\[
\phi(x) = \sqrt{e} \exp \left( - \frac{1}{2} x^2 \right).
\]
\end{corollary}
We note that the exponentially deformed dispersion of the linear Schr\"odinger equation is fully compatible with the Tsallis non-additive nonlinearity. This indicates that the ultrametric, fractal nature of the $p$-adic space is closely related to the framework of non-extensive statistical mechanics.

\section{Integrable AKNS Hierarchy with $p$-Deformed Dispersion}

While the $p$-logarithmic nonlinearity (\ref{ppLogSchrodinger2}) yields a non-integrable $U(1)$-invariant model supporting exact rest-frame Gaussons \cite{bb, BBM}, the same $p$-deformed dispersion relation $\omega_p(k) = \left[\frac{k^2}{2}\right]_p$ (in units $\hbar = m = 1$) can alternatively be nonlinearized within the integrable Ablowitz--Kaup--Newell--Segur (AKNS) hierarchy for the generic dispersive Nonlinear Schr\"odinger (NLS) equation  \cite{PashaevRelativ, P2, P3}.

The pair of complex conjugate linear $p$-dispersive Schr\"odinger equations (\ref{pDispersiveSchrodinger}) can be written as
\[
i\hbar \sigma_3 \frac{\partial}{\partial t}|\Psi(x,t)\rangle = \left[ \frac{1}{2m}\left(-i\hbar \sigma_3 \frac{\partial}{\partial x}\right)^2  \right]_p |\Psi(x,t)\rangle,
\]
where in the computational basis $|\Psi(x,t)\rangle = \Psi(x,t) |0\rangle + \bar\Psi(x,t)|1\rangle$. Here, expression in parenthesis represents the square of the linearized recursion operator for the NLS hierarchy ($\hbar=1$, $m=1$):
\[
\mathcal{R} = i \sigma_3 \frac{d}{d x} + 2i\kappa^2 |\Psi\rangle \int^x \langle \Psi| \sigma_3,
\]  
when the coupling constant $\kappa^2 =0$. The recursion operator for every dispersive term produces corresponding nonlinearity, so that by replacing the momentum operator of the linearized equation by this operator one yields the nonlinear Schr\"odinger equation for the related dispersion. 
\begin{definition}
The $p$-adic dispersive NLS equation is defined as
\begin{equation}
i\sigma_3 \frac{\partial}{\partial t}|\Psi(x,t)\rangle = \left[ \frac{1}{2} \mathcal{R}^2  \right]_p |\Psi(x,t)\rangle
= \frac{p^{\frac{1}{2}\mathcal{R}^2} - 1}{p - 1} |\Psi(x,t)\rangle.\label{padicNLS}
\end{equation}
\end{definition}
This system admits the Zakharov--Shabat Lax pair representation
\begin{equation}
\Phi_x = U(x,t;\lambda)\Phi, \qquad \Phi_t = V_p(x,t;\lambda)\Phi,
\end{equation}
where the spatial spectral matrix $U$ corresponds to the standard Zakharov-Shabat linear problem
\begin{equation}
U(x,t;\lambda) = -i \frac{\lambda}{2} \sigma_3 + \Psi(x,t)|1\rangle \langle 0| - \kappa^2 \bar\Psi(x,t)|0\rangle\langle 1|,
\end{equation}
and the $p$-deformed temporal matrix $V_p$ is generated from the dispersion relation $E_p(\lambda) = \left[\frac{1}{2}{\lambda^2}\right]_p$ via
\begin{equation}
V_p(x,t;\lambda) =  -iA\sigma_3 + C |1\rangle\langle 0| - \kappa^2 \bar{C} |0\rangle\langle 1|,
\end{equation}
where 
\[
A = -\frac{1}{2}\left[\frac{1}{2}{\lambda^2}\right]_p - 
i \kappa^2 \int^x \langle \Psi| \sigma_3 \frac{\left[\frac{1}{2}{\mathcal{R}}^2\right]_p - \left[\frac{1}{2}{\lambda^2}\right]_p}{\mathcal{R} - \lambda}|\Psi\rangle,
\]
and 
\[
C = \langle 0| \frac{\left[\frac{1}{2}{\mathcal{R}}^2\right]_p - \left[\frac{1}{2}{\lambda^2}\right]_p}{\mathcal{R} - \lambda}|\Psi\rangle,\qquad
\bar{C} = \langle 1| \frac{\left[\frac{1}{2}{\mathcal{R}}^2\right]_p - \left[\frac{1}{2}{\lambda^2}\right]_p}{\mathcal{R} - \lambda}|\Psi\rangle.
\]
The zero-curvature compatibility condition
\begin{equation}
U_t - V_{p,x} + [U, V_p] = 0
\end{equation}
reproduces the nonlinear evolution equation (\ref{padicNLS}).

Expanding (\ref{padicNLS}) in powers of $\ln p$ via the Bernoulli polynomials--analogously to the linear dispersion expansion--decomposes the integrable dynamics into an infinite tower of higher-order NLS flows:
\[
i \sigma_3 \frac{\partial}{\partial t} |\Psi\rangle = \frac{1}{2}\mathcal{R}^2 |\Psi\rangle + \sum_{n=1}^{\infty} \frac{(\ln p)^n}{(n+1)!} \left( B_{n+1}\!\left(\frac{1}{2}\mathcal{R}^2\right) - B_{n+1} \right) |\Psi\rangle.
\]
At leading order ($n=0$), this recovers the standard integrable cubic NLS equation $i\Psi_t + \frac{1}{2}\Psi_{xx} + \kappa^2|\Psi|^2\Psi = 0$, while higher terms in $\ln p$ generate the integrable NLS flows, guaranteeing an infinite hierarchy of conservation laws and exact $N$-soliton solutions.

 \section{Conclusion}

In this work, we have established a direct connection between $p$-adic string theory, $q$-deformed quantum calculus, and nonlinear wave dynamics by formulating the $p$-dispersive $p$-logarithmic nonlinear Schr\"odinger equation. Rewriting the static $p$-adic string tachyon equation in terms of the $q$-deformed derivative bracket with $q = p$ reveals that the non-local exponential operator $p^{-\frac{1}{2}\Delta}$ naturally pairs with the $U(1)$-invariant $p$-logarithmic nonlinearity $\mathrm{Ln}_p|\Psi| = \frac{|\Psi|^{p-1}-1}{p-1}$.

Using the evolution operator of the linear heat equation, we derived exact Gaussian squeezing identities that yield closed-form stationary Gausson solutions for both the $p$-adic string equation and the time-dependent $p$-dispersive nonlinear Schr\"odinger equation. In the linear regime, we obtained the $p$-deformed Galilean boost generator, constructed deformed Kamp\'e de F\'eriet polynomial solutions, and expressed the deformed energy dispersion and group velocity as series expansions in Bernoulli polynomials. In the nonlinear regime, we contrasted two complementary realizations of the $p$-deformed dispersion: a non-integrable $p$-logarithmic dynamics, where the non-local character of the $p$-adic kinetic operator breaks Galilean boost covariance and pins the exact Gausson to a preferred rest frame for $p > 1$, and an integrable AKNS hierarchy governed by a $p$-deformed zero-curvature Lax representation. Taken together, these results illustrate how passing from Archimedean continuous media to an underlying ultrametric, non-Archimedean geometry reshapes both the symmetry algebra of linear wave mechanics and the geometric-integrable structure of nonlinear evolution equations, while smoothly recovering the classical Bialynicki-Birula--Mycielski logarithmic Schr\"odinger equation and its standard Gausson in the continuous limit $p \to 1$.

%

\end{document}